%% file: main.tex
\documentclass{article}

\usepackage{microtype}
\usepackage{graphicx}
\usepackage{subcaption}
\usepackage{booktabs} %
\usepackage{multirow} %
\usepackage[table]{xcolor} %
\usepackage{float}    %
\usepackage{pifont} %
\usepackage{hyperref}

\usepackage[preprint]{icml2026}

\usepackage{amsmath}
\usepackage{amssymb}
\usepackage{mathtools}
\usepackage{amsthm}

\usepackage[capitalize,noabbrev]{cleveref}

\theoremstyle{plain}

\theoremstyle{definition}

\theoremstyle{remark}

\usepackage{soul}
\usepackage[textsize=tiny]{todonotes}

\definecolor{oursdark}{HTML}{C4501F}
\definecolor{oursbg}{HTML}{FCEBDD}
\definecolor{linkblue}{HTML}{1F5FAD}
\newcommand{\oursrow}{}  %
\hypersetup{colorlinks=true, linkcolor=oursdark, citecolor=linkblue, urlcolor=linkblue}

\newcommand{\sellname}{PAIR}
\newcommand{\tokname}{PairCode}
\newcommand{\titlePaper}{Factorizing Sequences for Generative Recommendation}

\newif\ifreviewmode
\reviewmodetrue     %
\input{review_macros}

\icmltitlerunning{\titlePaper}

\usepackage{pifont}

\usepackage{dsfont}
\let\oldmathbb\mathbb
\renewcommand{\mathbb}[1]{%
  \ifnum\pdfstrcmp{#1}{1}=0 \mathds{1}\else\oldmathbb{#1}\fi
}

\begin{document}
\twocolumn[
  \icmltitle{\titlePaper}

  \icmlsetsymbol{equal}{*}

  \begin{icmlauthorlist}
    \icmlauthor{Ahmad Bin Rabiah}{u1}
    \icmlauthor{Xiangyi Chen}{u2}
    \icmlauthor{Julian McAuley}{u1}
  \end{icmlauthorlist}

  \icmlaffiliation{u1}{University of California, San Diego}
  \icmlaffiliation{u2}{University of Minnesota, Twin Cities}

  \icmlcorrespondingauthor{Ahmad Bin Rabiah}{abinrabiah@ucsd.edu}

  \icmlkeywords{Machine Learning, ICML, Generative Recommendation, Semantic IDs}

  \vskip 0.3in
]

\printAffiliationsAndNotice{}  %

\begin{abstract}
    A user who buys a camp stove often buys a pot next, yet a typical generative recommender trained on such purchases can still recommend other stoves. The recommender fails because the semantic ID (SID) it generates for each item is fixed from that item's content before training, so items that could substitute for each other share an SID prefix. To change which items share a prefix, interaction sequences must shape the SID of the generated item, and even then a shared prefix is symmetric and cannot record which item comes next. We therefore introduce \sellname{}, which factorizes the sequence. Which items are used together shapes the SID, and which item comes next shapes the ranking. The tokenizer of \sellname{}, \tokname{}, gives items used together the same first token, learned from consecutive pairs counted in either order. \sellname{} then re-ranks the decoded candidates with the direction of those pairs. Because the first token pools evidence across the items that share it, older history items can be represented by their first token alone, which further improves accuracy. On three datasets, \sellname{} improves NDCG@10 by 5.0\% to 15.1\% over the strongest baseline, with the largest gains on rare items.
\end{abstract}

\input{sections/intro}
\input{sections/related_work}
\input{sections/method}
\input{sections/experiments}
\input{sections/conclusion}

\bibliography{references}
\bibliographystyle{icml2026}

\newpage
\appendix
\onecolumn
\input{sections/appendix}

\end{document}

%% file: review_macros.tex
\usepackage{amsmath}
\usepackage{xcolor}
\usepackage{soul}

\soulregister\eqref7
\soulregister\ref7
\soulregister\cite7
\soulregister\citep7
\soulregister\citet7
\soulregister\sellname7

\newcommand{\reviewmathhl}[1]{\mathpalette\reviewmathhlaux{#1}}
\newcommand{\reviewmathhlaux}[2]{\colorbox{yellow!60}{$#1#2$}}

\ifreviewmode
  \newcommand{\review}[1]{%
    \ifmmode
      \reviewmathhl{#1}%
    \else
      {\sethlcolor{yellow!60}\hl{#1}}%
    \fi
  }
  \newcommand{\reviewsuggest}[2]{%
    \ifmmode
      \reviewmathhl{#1}\text{ \textcolor{red}{[#2]}}%
    \else
      {\sethlcolor{yellow!60}\hl{#1}} \textcolor{red}{[#2]}%
    \fi
  }
  \newcommand{\revieweq}[1]{\par\noindent\textcolor{red}{\small\textit{[#1]}}\par}
\else
  \newcommand{\review}[1]{#1}
  \newcommand{\reviewsuggest}[2]{#1}
  \newcommand{\revieweq}[1]{}
\fi

%% file: sections/intro.tex
\section{Introduction}
\label{sec:introduction}

Generative recommendation (GR)~\citep{rajput2023recommender,hou2025actionpiece,wei2026past} frames sequential recommendation~\citep{kang2018self} as autoregressive generation over discrete \emph{Semantic IDs} (SIDs)~\citep{rajput2023recommender,ju2025generative,he2026plum}.
Representing each item as a short sequence of tokens gives the generator a compact vocabulary and organizes the catalog into a shared prefix tree.
In two-stage GR, item SIDs are constructed before the autoregressive recommender is trained~\citep{rajput2023recommender}.
Once SIDs are fixed, recommender training cannot reshape the prefix tree, while beam-search pruning eliminates all items beneath a discarded branch~\citep{zhuo2020learning}.
Therefore, which items share a prefix matters most when the next item is used with the previous ones rather than substituting for them.

\begin{figure}[t]
    \centering
    \includegraphics[width=\columnwidth,keepaspectratio]{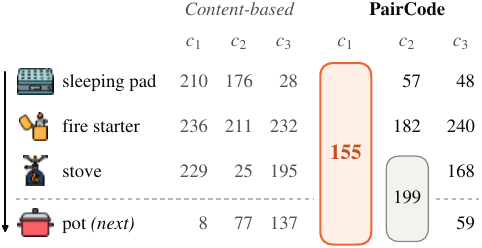}
    \caption{Content-based SIDs split items that users take one after another, and \tokname{} keeps them together. SIDs of four camping items on Amazon Sports, with the first three tokens shown. A content-based tokenizer (RQ-VAE~\citep{rajput2023recommender}) assigns each item a different first token, whereas \tokname{} assigns all four the first token 155 (orange), and the stove and the pot also share their second token 199 (gray).}
    \label{fig:motivation}
    \vspace{-20pt}
\end{figure}
In Figure~\ref{fig:motivation}, a content-based tokenizer built from item metadata assigns four different first tokens to a sleeping pad, fire starter, stove, and pot.
The generator can learn to predict the pot from this history, but the tokenizer has already determined which items share the pot's prefix.
Prior behavioral approaches build tokens from global co-occurrence~\citep{hua2023p5cid,he2026plum} or collaborative-filtering embeddings~\citep{wang2024learnable}, learn token assignments jointly with the recommender~\citep{liu2025generative}, or merge features in context~\citep{hou2025actionpiece}.
ActionPiece~\citep{hou2025actionpiece} merges the features of adjacent actions into the tokens of the history, so an item's tokens change with its context, but it still predicts the next item from that item's own features.
Items that users take one after another can therefore still fall under different prefixes.
For items used together to share a prefix, consecutive transitions should inform the SID of the target item.

This leads to our research question.
In two-stage GR, where each item has one SID fixed before the recommender is trained, which information in the order of interactions should shape the shared prefixes, and which should be left to ranking?
We answer this question with one observation.
Sharing a prefix is \textit{symmetric}, while predicting the next item is \textit{directional}.
For prefix assignment, we count how often the stove and pot occur consecutively in either order.
For ranking the pot after the stove, we count how often the pot follows the stove.

\begin{figure*}[t]
    \centering
    \begin{subfigure}[t]{0.45\textwidth}
        \centering
        \includegraphics[width=\linewidth,keepaspectratio]{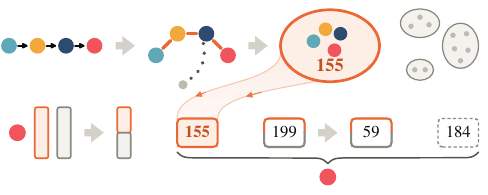}
        \vspace{-20pt}
        \caption{SID construction}
        \label{fig:pipeline_sid}
    \end{subfigure}
    \hfill
    \begin{subfigure}[t]{0.45\textwidth}
        \centering
        \includegraphics[width=\linewidth,keepaspectratio]{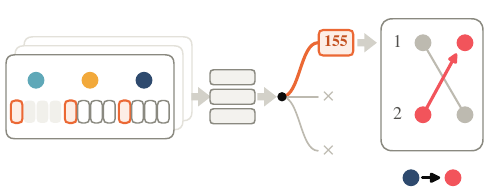}
        \vspace{-20pt}
        \caption{Generation and re-ranking}
        \label{fig:pipeline_ranking}
    \end{subfigure}
    \caption{\sellname{} uses each consecutive pair twice, once in either order to build the first token (a) and once with its direction to re-rank the candidates (b). The dots are the four camping items of Figure~\ref{fig:motivation}. (a) \tokname{} learns relational embeddings from consecutive transitions pooled in both directions (orange) and text neighbors (dotted). $k$-means assigns $c_1$, residual quantization of the joined relational and text embeddings (orange over gray) assigns $(c_2, c_3)$ after it, and $c_4$ reduces collisions, shown for the pot. (b) In each history view, older items are more often truncated to $c_1$. Beam search retains the pot, and the directed transition from stove to pot moves it to first place.}
    \label{fig:pipeline}
    \vspace{-10pt}
\end{figure*}

We introduce \textbf{p}refix \textbf{a}ssignment and \textbf{i}tem \textbf{r}anking (\textbf{\sellname{}}), a framework for generative recommendation that uses the same consecutive item pairs to build shared prefixes and to rank candidates, as shown in Figure~\ref{fig:pipeline}.
During \textbf{(1) SID construction}, our tokenizer \textbf{\tokname{}} pools counts across both directions and combines them with item-metadata similarity to learn relational embeddings~\citep{belkin2003laplacian}.
We cluster these embeddings to assign the first token, then hold it fixed while residual quantization~\citep{rajput2023recommender} refines the ID.
During \textbf{(2) directed transition re-ranking}, we use the original directed counts to rank the candidates that survive beam search.
\sellname{} thus factorizes each sequence into its symmetric part, which shapes the shared prefixes, and its directional part, which ranks the candidates.

Across three benchmark datasets~\citep{mcauley2015image}, \sellname{} improves NDCG@10 by 5.0\% to 15.1\% over the strongest baseline on each dataset.
Without re-ranking or other inference-time additions, \tokname{} also exceeds the compared tokenizers on all three datasets.
To see where the tokenizer makes a difference, we track rare targets through beam search.
After the first decoding step, rare-target survival is similar for \tokname{}, RQ-VAE, and content $k$-means.
By the final step, $1.4$-$2.2$ times as many survive with \tokname{} as with content $k$-means, and $2.8$-$6.2$ times as many as with RQ-VAE.

%% file: sections/related_work.tex
\section{Related Work}
\label{sec:related}

\paragraph{Semantic IDs for generative recommendation.}
Generative recommendation predicts an item by generating its SID from a user's interaction history~\citep{geng2022p5,rajput2023recommender}. SIDs encode items with discrete tokens from a shared vocabulary, allowing models to reuse representations across items~\citep{hou2023vqrec}. TIGER~\citep{rajput2023recommender} uses residual quantization of item content embeddings to construct hierarchical SIDs. Subsequent work improves the representations used for semantic indexing~\citep{jin2024lmindexer,he2026geosid}, incorporates multimodal content~\citep{zhai2025multimodal}, or explores parallel ID generation~\citep{hou2025generating}. In the autoregressive setting, the SID hierarchy determines which items share early prediction targets.
Behavioral evidence can guide both the representations and the objectives used to learn these identifiers. Some methods derive discrete codes from collaborative embeddings~\citep{wang2024colarec,qu2025tokenrec}. Others align content representations or codes with interaction signals~\citep{zheng2024adapting,wang2024learnable,he2026plum}, or couple tokenizer and recommender training~\citep{liu2025generative,fu2026diger,bai2026bloger}. ActionPiece~\citep{hou2025actionpiece} makes tokenization context-dependent by merging recurring features within and across actions, while personalized tokenizers condition item codes on user histories~\citep{zhong2026pctx}.
We focus on the setting in which each item is assigned a fixed SID learned prior to recommender training and ask how the tokenizer and the recommender should each use the order of interactions.

\paragraph{Organizing shared prefixes.}
Hierarchical SIDs organize items through shared initial tokens, or prefixes. P5-CID~\citep{hua2023p5cid} recursively clusters a graph that connects items appearing in the same user histories. GrIS~\citep{medvedev2026gris} builds every SID level from a symmetrized graph of consecutive items. Related approaches organize item relationships through learned tree structures or topology-preserving codes~\citep{si2024seater,liu2026topotok,hadad2026adaptive}.
The information assigned to each level determines where different item relationships influence generation. Guided SID~\citep{wang2026guidedsid} fixes coarse assignments using categorical attributes, while CoFiRec~\citep{wei2026cofirec} places collaborative information at the finest level of a content hierarchy. \tokname{} fixes the first token by clustering embeddings learned from consecutive item pairs, counted in either order, and from text neighbors, so items that users take one after another can share an SID prefix even when content-based SIDs separate them. The middle tokens combine relational and text features without changing the first token, and the direction of the pairs is left to ranking.

\paragraph{Prefix survival and candidate re-ranking.}
Sequential and generative recommenders learn user preferences from interaction histories~\citep{kang2018self,sun2019bert4rec,wu2019srgnn,wei2026past}. With hierarchical SIDs, candidates must also survive successive beam-search decisions, since pruning a prefix excludes all items beneath it~\citep{zhuo2020learning}. Recent methods make training aware of prefix survival~\citep{yu2026apao,yang2026bear} or use personalized item evidence to guide prefixes before pruning~\citep{wang2026understanding,zou2026residreachability}. PATH~\citep{sun2026history} leverages interaction histories to improve the recommender's ability to predict early SID prefixes and calibrate the scores of completed candidates. \sellname{} uses symmetric pair counts to construct the first SID token, improving the survival of less popular items, and directed pair counts to re-rank the candidates generated by beam search.

%% file: sections/method.tex
\section{Method}
\label{sec:method}

In this section, we introduce \textbf{\tokname{}}, an SID tokenizer that pools counts of consecutive interactions in either direction to learn which items share a first token.
Our generative recommendation model \textbf{\sellname{}} uses these SIDs to generate candidates and the original directed counts to re-rank them (Figure~\ref{fig:pipeline}).
First, we formulate the task and define which items beam search can reach in Section~\ref{sec:method_prelim}.
We then describe \tokname{} in Section~\ref{sec:method_sid} and explain how \sellname{} generates and re-ranks candidates in Section~\ref{sec:method_model}.
Finally, we discuss compatibility with existing GR models and computational overhead in Section~\ref{sec:method_discussion}.

\subsection{Problem Formulation}
\label{sec:method_prelim}

Given a user's historical interaction sequence $h = (i_1, i_2, \ldots, i_T)$ ordered by timestamp from an item set $\mathcal{I}$, the task is to predict the next item $y = i_{T+1}$ that the user will interact with.

\textbf{Items as static semantic IDs.}
To avoid a large embedding table that grows with $|\mathcal{I}|$, generative recommenders map each item $i \in \mathcal{I}$ to a tuple of $L$ discrete tokens, $c(i) = (c_1(i), \ldots, c_L(i))$ with $c_\ell(i) \in \{0, \ldots, K_\ell - 1\}$, where $K_\ell$ is the codebook size at level $\ell$.
The first $\ell$ tokens $c_{\leq \ell}(i)$ form the length-$\ell$ prefix of item $i$, and the SIDs of all items form a prefix tree.
In two-stage frameworks~\citep{rajput2023recommender,hua2023p5cid,he2026plum}, this item-to-SID mapping is built once before training and stays fixed.

\textbf{Generation and beam search.}
Replacing each item in $h$ with its SID converts the user's history into a token sequence.
An autoregressive model $p_\theta$ is then trained to generate the target item's tokens step by step:
\begin{equation}
    p_\theta(c(y) \mid h)
    =
    \prod_{\ell=1}^{L}
    p_\theta\!\left(
        c_\ell(y) \mid h, c_{<\ell}(y)
    \right),
    \label{eq:gr}
\end{equation}
where $c_{<\ell}(y)$ denotes the previously generated prefix tokens of $y$.
At inference, beam search keeps only the $N$ most probable prefixes at each level $\ell$ under Eq.~\eqref{eq:gr}.
We call an item \emph{reachable} if its prefix is kept at every level; the reachable items form the candidate set $\mathcal{B}(h)$.

\textbf{Reachability and ordering.}
Two factors govern recommendation accuracy.
The first is reachability, where the tokenizer defines the branches, and beam search uses the generator's scores to decide which prefixes survive.
The first token is chosen from $h$ alone, so $y$ survives the first level only if $c_1(y)$ is among the $N$ first tokens the model ranks highest given $h$.
Sharing a prefix ($c_{\leq \ell}(i) = c_{\leq \ell}(j)$) is a \emph{symmetric} relation between items.
When SIDs are built from item content alone, items that could substitute for each other share prefixes, so items that follow each other, such as the stove and pot of Figure~\ref{fig:motivation}, can fall into different branches, and beam search may prune the target before re-ranking.
A tokenizer should therefore place items that follow each other under shared prefixes.
The second factor is ordering within $\mathcal{B}(h)$, which depends on next-item evidence.
This evidence is \emph{directional}, since item $j$ often follows $i$ but not the reverse~\citep{kang2018self}, and a symmetric prefix cannot express this direction.

\subsection{SID Construction with \tokname{}}
\label{sec:method_sid}

We aim to build a tokenizer that places items that follow each other under shared prefixes.
The tokenizer uses the symmetric part of the transitions and leaves their direction to ranking (Section~\ref{sec:method_rerank}).
It first learns relational embeddings from these transitions (Section~\ref{sec:method_graph}), then converts them into a prefix-preserving $L$-token SID (Section~\ref{sec:method_tokens}).
Algorithm~\ref{alg:seqtok} summarizes the full procedure.

\subsubsection{Relational Item Embeddings}
\label{sec:method_graph}

We first learn item embeddings in which items that follow each other in user histories lie close together, while sparsely observed items stay close to items with similar content.

\textbf{Symmetric transition counts.}
We count how often items follow each other in training sequences and pool the two orders.
Let $n_{ij}$ count how often item $j$ immediately follows a distinct item $i$.
We use the symmetric count $w_{ij} = w_{ji} = n_{ij} + n_{ji}$, i.e., how often $i$ and $j$ appear consecutively in either order.

\textbf{Text neighbors.}
Relying on interaction sequences alone leaves sparse and long-tail items poorly connected, which makes their relational embeddings noisy or isolated.
To anchor these items, we build a sparse $k$-nearest-neighbor graph $\mathcal{N}_{\mathrm{text}}$ over pretrained item text embeddings $\{t_i\}$, with edge weights $s_{ij} = \max(\cos(t_i, t_j), 0)$, scaled by a content weight $\lambda > 0$.
In particular, items with few or no training interactions remain connected through $\mathcal{N}_{\mathrm{text}}$ and are placed near content-similar neighbors rather than isolated.

\textbf{Relational objective.}
Our goal is to learn an embedding $z_i \in \mathbb{R}^d$ for each item $i$ that places strongly connected items close together, without letting all embeddings collapse to a constant vector.
We write $Z = \{z_i\}_{i \in \mathcal{I}}$ for the set of all embeddings.
Let $\operatorname{deg}(i) = \sum_{j} \bigl[w_{ij} + \lambda (s_{ij} + s_{ji})\bigr]$ denote the weighted degree of item $i$, i.e., its total edge weight.
Following~\citet{belkin2003laplacian}, we minimize:
\begin{align}
    \mathcal{L}(Z) &= \sum_{i<j} w_{ij} \|z_i - z_j\|_2^2
    + \lambda \!\sum_{(i,j)\in\mathcal{N}_{\mathrm{text}}}\! s_{ij} \|z_i - z_j\|_2^2 \nonumber \\
    &\quad + \beta_1 \Bigl\| \sum_{i\in\mathcal{I}} \operatorname{deg}(i)\, z_i z_i^\top - I_d \Bigr\|_F^2 \nonumber \\
    &\quad + \beta_2 \Bigl\| \sum_{i\in\mathcal{I}} \operatorname{deg}(i)\, z_i \Bigr\|_2^2,
    \label{eq:slow}
    \vspace{-10pt}
\end{align}
where $\beta_1, \beta_2 > 0$ weight the anti-collapse terms.
The $w_{ij}$ term pulls items that follow each other together, so that items linked by frequent transitions lie close in the embedding space.
Both directions of a pair give the same squared distance in this term, so flipping every pair would leave the SIDs unchanged.
The $\lambda$ term keeps sparsely observed items near their text neighbors.
The $\beta_1$ term keeps the embedding dimensions non-zero and non-redundant, and the $\beta_2$ term keeps them centered, which together prevent trivial collapse.
We optimize $\mathcal{L}(Z)$ by gradient descent over the sparse edge list and $\ell_2$-normalize the embeddings (Appendix~\ref{app:hparams}).

\textbf{Two content weights.}
A single $\lambda$ gives all tokens the same balance between transitions and text.
However, the tokens play different roles.
The first token decides which beam branch an item falls in, while the middle tokens $c_2, \ldots, c_{L-1}$ separate items within a branch.
To allow a different balance for each role, we solve Eq.~\eqref{eq:slow} twice, once with $\lambda = \lambda_c$ to obtain $Z^{(c)}$ for the first token and once with $\lambda = \lambda_q$ to obtain $Z^{(q)}$ for the middle tokens.

\subsubsection{Prefix-Preserving Quantization}
\label{sec:method_tokens}

We then convert the relational embeddings into an $L$-token SID, one level at a time, so that content shapes the tokens after the first one but never changes the first.

\textbf{First token ($c_1$).}
To place items that follow each other in the same beam branch, we assign the first SID token by partitioning the relational embeddings $Z^{(c)}$ into $K_1$ clusters with $k$-means, $\{c_1(i)\}_{i \in \mathcal{I}} = \operatorname{KMeans}_{K_1}(\{z_i^{(c)}\}_{i \in \mathcal{I}})$.
Because $Z^{(c)}$ captures local transitions, functionally distinct items that occur consecutively can share the first token $c_1$ and enter the same beam branch.

\textbf{Middle tokens ($c_2, \ldots, c_{L-1}$).}
To distinguish individual items that share a first token, we combine relational and content features while keeping the first token fixed.

\emph{Combined representation.}
To let the middle tokens use both behavior and content, we concatenate the two embeddings of each item.
Let $\bar{t}_i \in \mathbb{R}^{d_t}$ denote the unit-normalized PCA projection of item $i$'s text embedding.
We form the combined representation $x_i = \frac{1}{\sqrt{2}} [\, z_i^{(q)};\, \bar{t}_i \,]$, where $1/\sqrt{2}$ gives $x_i$ unit norm and both embeddings equal weight.

\emph{Constrained residual quantization.}
Training an unconstrained RQ-VAE~\citep{rajput2023recommender} directly on $\{x_i\}$ from level 1 optimizes feature reconstruction and can overwrite our behavioral prefix boundaries with content-based clusters.
Instead, we hold each item's first token $c_1(i)$ fixed during RQ-VAE training, learn one level-1 codebook vector per first token to compute the first residual, and apply $L - 2$ subsequent residual quantization stages to produce $c_2(i), \ldots, c_{L-1}(i)$.

\textbf{Last token ($c_L$).}
Items can still collide, i.e., share all of $(c_1, \ldots, c_{L-1})$, so we append a last token to separate them.
TIGER~\citep{rajput2023recommender} resolves collisions with a per-bucket counter, which gives token $0$ to most items.
We instead set $c_L(i) = \operatorname{index}(i) \bmod K_L$, where $\operatorname{index}(i)$ is the zero-based integer index of item $i \in \mathcal{I}$.
This assigns the last token across the codebook without relying on a per-bucket counter.
The result is the static $L$-token identifier $c(i) = (c_1(i), \ldots, c_L(i))$, with $L = 4$ in practice to match prior SID baselines~\citep{wei2026past}.
\begin{algorithm}[t]
\small
\caption{SID construction with \tokname{}}
\label{alg:seqtok}
\renewcommand{\algorithmiccomment}[1]{\hfill{\color{gray}$\triangleright$~#1}}
\begin{algorithmic}[1]
\INPUT Sequences $\mathcal{D}$, text embeddings $\{t_i\}$, weights $\lambda_c, \lambda_q$
\OUTPUT Static SIDs $\{c(i)\}_{i \in \mathcal{I}}$
\STATE $W \gets \operatorname{PairCounts}(\mathcal{D})$ \COMMENT{pairs, either order}
\STATE $\mathcal{N}_{\mathrm{text}} \gets \operatorname{TextNeighbors}(\{t_i\})$ \COMMENT{text neighbors}
\STATE $Z^{(c)}, Z^{(q)} \gets \operatorname{RelationalEmbed}(W, \mathcal{N}_{\mathrm{text}})$ \COMMENT{Eq.~\eqref{eq:slow}}
\STATE $c_1 \gets \operatorname{KMeans}(Z^{(c)}, K_1)$ \COMMENT{first token}
\STATE $c_{2:L-1} \gets \operatorname{RQ}(Z^{(q)}, \{\bar{t}_i\} \mid c_1)$ \COMMENT{middle tokens}
\STATE $c_L(i) \gets \operatorname{index}(i) \bmod K_L$ for all $i$ \COMMENT{last token}
\STATE \textbf{return} $c(i) = (c_1(i), \ldots, c_L(i))$ for all $i \in \mathcal{I}$
\end{algorithmic}
\end{algorithm}
\subsection{Generation with Directed Re-ranking}
\label{sec:method_model}
Given the static SIDs, we train a standard autoregressive generator (Section~\ref{sec:method_backbone}), decode candidates with beam search (Section~\ref{sec:method_decoding}), and order them with directed transitions at inference (Section~\ref{sec:method_rerank}).

\subsubsection{Training on Truncated Histories}
\label{sec:method_backbone}

\textbf{Backbone.}
Following prior work~\citep{rajput2023recommender,hou2025actionpiece}, we train a T5 encoder--decoder~\citep{raffel2020exploring} on the tokenized sequences with the next-token prediction objective in Eq.~\eqref{eq:gr}.
Dataset-specific hyperparameters and training details are provided in Appendix~\ref{app:hparams}.

\textbf{History truncation.}
To regularize long histories, we truncate older items during training.
We keep the full SID of the $\delta$-th most recent item ($\delta = 0$ for the last one) with probability $\rho^\delta$ ($\rho \in (0, 1]$), and otherwise truncate it to its first token $c_1(i)$.
We truncate rather than drop an older item because its first token remains informative.
Since $c_1(i)$ is a function of $i$, the chain rule of mutual information~\citep{cover1991elements} splits what a history item $i$ tells about the target $y$ into two parts:
\begin{equation}
    I(i;\, y)
    =
    \underbrace{I\big(c_1(i);\, y\big)}_{\text{kept by truncation}}
    +
    \underbrace{I\big(i;\, y \mid c_1(i)\big)}_{\text{lost by truncation}}.
    \label{eq:trunc}
\end{equation}
Dropping the item would lose both parts, so truncation keeps exactly the first part, and the size of that part depends on what the first token encodes.

\subsubsection{Multi-View Decoding}
\label{sec:method_decoding}
To make decoding robust to which history items are truncated, we decode multiple stochastically truncated views of $h$ via beam search and merge their candidate lists using reciprocal-log rank aggregation~\citep{hou2025actionpiece}, which sums $1/\log_2(r+2)$ over views, with $r$ the candidate's zero-based rank in each view.
With multiple views, the candidate set $\mathcal{B}(h)$ is the top $N$ of the merged list, with an aggregated zero-based rank $r_j$ for each candidate $j \in \mathcal{B}(h)$.

\subsubsection{Directed Transition Re-ranking}
\label{sec:method_rerank}

\textbf{Prefix coupling dilutes transitions.}
The generator ranks the candidates in $\mathcal{B}(h)$, but it does so token by token, so items under the same prefix share probability mass.
This sharing helps generalization across related items, but it also blurs which specific item follows which~\citep{ding2026memorization}, the directional relation of Section~\ref{sec:method_prelim}.
To restore this order without changing the symmetric prefix tree, we re-rank $\mathcal{B}(h)$ at inference only.

\textbf{Normalized transition score.}
To measure how strongly a recent item points to a candidate, we reuse the directed counts $n_{ij}$ from Section~\ref{sec:method_graph}, with totals $n_{i\cdot} = \sum_j n_{ij}$ (how often $i$ is followed by any item) and $n_{\cdot j} = \sum_i n_{ij}$ (how often $j$ follows any item).
To prevent popular items from dominating the transition scores, we divide each count by how often $i$ and $j$ appear in transitions overall:
\begin{equation}
    A_{ij}
    =
    \frac{1}{\sigma}\,
    \frac{n_{ij}}
    {\sqrt{(n_{i\cdot} + \tau)(n_{\cdot j} + \tau)}},
    \label{eq:transition}
\end{equation}
where $\tau$ is the average number of transitions out of an item.
Adding $\tau$ to both totals keeps pairs of rare items from receiving large scores.
The constant $\sigma$ is the standard deviation of the unscaled scores over pairs with $n_{ij} > 0$, which puts the scores on a unit scale so that the same re-ranking weight works across datasets.

\textbf{Re-scoring.}
We re-score each candidate $j \in \mathcal{B}(h)$ by combining its rank $r_j$ from decoding with directed transition scores from a window of the user's last $m$ items:
\begin{equation}
    \operatorname{score}(j \mid h)
    =
    -\log_2(r_j + 2)
    +
    \alpha \sum_{\delta=0}^{m-1} \gamma^\delta A_{i_{T-\delta}, j},
    \label{eq:rerank}
\end{equation}
where $i_{T-\delta}$ is the $\delta$-th most recent history item.
The first term turns the rank into a score that decreases slowly with rank.
The weight $\alpha > 0$ sets the strength of the transition signal, and $\gamma \in (0, 1]$ discounts older items.
Re-ranking only reorders $\mathcal{B}(h)$, so it cannot recover targets that beam search has already pruned.

\subsection{Discussion}
\label{sec:method_discussion}

\textbf{Compatibility with existing GR models.}
\tokname{} assigns each item a single static SID that remains fixed across input sequences and is built independently of the autoregressive generator~\citep{liu2025generative}.
Any sequence-to-sequence or causal generator~\citep{raffel2020exploring,zheng2024adapting,zhai2024actions} can therefore be trained on the tokenized sequences without architectural changes, and directed re-ranking adds no trainable parameters.

\textbf{Computational overhead.}
The tokenizer is built once before training, avoiding joint tokenizer-generator updates during model training~\citep{liu2025generative}.
Each gradient step of Eq.~\eqref{eq:slow} processes the $|E|$ sparse edge pairs (transitions and up to $k|\mathcal{I}|$ text neighbors) and updates the $|\mathcal{I}|$ embeddings along with the $d$-dimensional regularization terms, costing $O(|E|\,d + |\mathcal{I}|\,d^2)$ time and $O(|E| + |\mathcal{I}|\,d + d^2)$ memory (linear in $|E|$ and $|\mathcal{I}|$ for fixed $d$).
During training and decoding, the autoregressive generator predicts each token from a codebook of size $K_\ell$, independent of $|\mathcal{I}|$.
At inference, multi-view decoding runs beam search once per history view, scaling linearly with the number of views, while directed re-ranking performs at most $m\,|\mathcal{B}(h)|$ table lookups, which is negligible relative to beam search.

%% file: sections/experiments.tex
\begin{table}[t]
    \centering
    \caption{Dataset statistics after filtering. ``Avg.\ length'' is the mean number of interactions per user sequence.}
    \label{tab:data}
    \small
    \begin{tabular*}{\columnwidth}{@{\extracolsep{\fill}}lrrrr}
        \toprule
        Dataset & Users & Items & Interactions & Avg.\ length \\
        \midrule
        \textbf{Beauty} & 22,363 & 12,101 & 198,502 & 8.88 \\
        \textbf{Sports} & 35,598 & 18,357 & 296,337 & 8.32 \\
        \textbf{CDs}    & 75,258 & 64,443 & 1,097,592 & 14.58 \\
        \bottomrule
    \end{tabular*}
    \vspace{-10pt}
\end{table}

\begin{table*}[t]
\centering
\caption{\sellname{} outperforms ID-based and generative baselines across all three Amazon Reviews datasets~\citep{mcauley2015image}. ``R@$K$'' and ``N@$K$'' denote Recall@$K$ and NDCG@$K$, ``Impr.'' is the relative gain of \sellname{} over the strongest baseline, and ``--'' denotes unreported results. The best and second-best results are \textbf{boldfaced} and \underline{underlined}, respectively.}
\label{tab:main}
\small
\setlength{\tabcolsep}{4.2pt}
\begin{tabular}{l@{\hspace{8pt}}rrrr@{\hspace{14pt}}rrrr@{\hspace{14pt}}rrrr}
\toprule
 & \multicolumn{4}{c}{\textbf{Beauty}} & \multicolumn{4}{c}{\textbf{Sports}} & \multicolumn{4}{c}{\textbf{CDs}} \\
\cmidrule(lr){2-5}\cmidrule(lr){6-9}\cmidrule(lr){10-13}
Method & R@5 & N@5 & R@10 & N@10 & R@5 & N@5 & R@10 & N@10 & R@5 & N@5 & R@10 & N@10 \\
\midrule
\multicolumn{13}{@{}l}{\textit{ID-based}} \\
BERT4Rec & .0203 & .0124 & .0347 & .0170 & .0115 & .0075 & .0191 & .0099 & .0326 & .0201 & .0547 & .0271 \\
SASRec & .0387 & .0249 & .0605 & .0318 & .0233 & .0154 & .0350 & .0192 & .0351 & .0177 & .0619 & .0263 \\
\addlinespace[3pt]
\multicolumn{13}{@{}l}{\textit{Generative, content-based tokens}} \\
TIGER & .0454 & .0321 & .0648 & .0384 & .0264 & .0181 & .0400 & .0225 & .0492 & .0329 & .0748 & .0411 \\
HSTU & .0469 & .0314 & .0704 & .0389 & .0258 & .0165 & .0414 & .0215 & .0417 & .0275 & .0638 & .0346 \\
SPM-SID & .0475 & .0321 & .0714 & .0399 & .0280 & .0180 & .0446 & .0234 & .0509 & .0337 & .0778 & .0424 \\
RPG & .0550 & .0381 & \underline{.0809} & .0464 & .0314 & .0216 & .0463 & .0263 & .0498 & .0338 & .0735 & .0415 \\
MHL & \underline{.0574} & \underline{.0424} & .0795 & \underline{.0495} & \underline{.0359} & \underline{.0249} & \underline{.0511} & \underline{.0298} & -- & -- & -- & -- \\
\addlinespace[3pt]
\multicolumn{13}{@{}l}{\textit{Generative, co-occurrence-based tokens}} \\
P5-CID & .0468 & .0315 & .0701 & .0400 & .0287 & .0179 & .0426 & .0224 & .0505 & .0326 & .0785 & .0416 \\
ActionPiece & .0511 & .0340 & .0775 & .0424 & .0316 & .0205 & .0500 & .0264 & \underline{.0544} & \underline{.0359} & \underline{.0830} & \underline{.0451} \\
\midrule
\oursrow \sellname{} & \textbf{.0611} & \textbf{.0444} & \textbf{.0861} & \textbf{.0525} & \textbf{.0367} & \textbf{.0258} & \textbf{.0539} & \textbf{.0313} & \textbf{.0624} & \textbf{.0440} & \textbf{.0868} & \textbf{.0519} \\
\oursrow \quad\textcolor{gray}{\footnotesize $\pm$ std} & \textcolor{gray}{\footnotesize .0011} & \textcolor{gray}{\footnotesize .0005} & \textcolor{gray}{\footnotesize .0019} & \textcolor{gray}{\footnotesize .0007} & \textcolor{gray}{\footnotesize .0005} & \textcolor{gray}{\footnotesize .0005} & \textcolor{gray}{\footnotesize .0005} & \textcolor{gray}{\footnotesize .0005} & \textcolor{gray}{\footnotesize .0005} & \textcolor{gray}{\footnotesize .0002} & \textcolor{gray}{\footnotesize .0008} & \textcolor{gray}{\footnotesize .0003} \\
\oursrow Impr. & +6.4\% & +4.7\% & +6.4\% & +6.1\% & +2.2\% & +3.6\% & +5.5\% & +5.0\% & +14.7\% & +22.6\% & +4.6\% & +15.1\% \\
\bottomrule
\end{tabular}
\vspace{-10pt}
\end{table*}

\section{Experiments}
\label{sec:exp}

\subsection{Experimental Setup}
\label{sec:exp_setup}

\paragraph{Datasets.}
We use three categories of the Amazon Reviews dataset~\citep{mcauley2015image}: Beauty, Sports and Outdoors (Sports), and CDs and Vinyl (CDs).
Each user's reviews are treated as interactions and sorted by time into an item sequence.
Following the leave-last-out protocol~\citep{kang2018self,rajput2023recommender}, the last item of each sequence is used for testing and the second-to-last for validation.
Table~\ref{tab:data} gives their statistics.
Further dataset details in Appendix~\ref{app:exp}.

\paragraph{Compared methods.}
We compare \sellname{} with two groups of methods:
(1)~ID-based sequential recommenders, which learn one embedding per item: BERT4Rec~\citep{sun2019bert4rec} and SASRec~\citep{kang2018self};
(2)~generative recommenders, which represent each item as a short sequence of discrete tokens and decode it token by token, each building these tokens in a different way: TIGER~\citep{rajput2023recommender}, P5-CID~\citep{hua2023p5cid}, HSTU~\citep{zhai2024actions}, SPM-SID~\citep{singh2024better}, ActionPiece~\citep{hou2025actionpiece}, RPG~\citep{hou2025generating}, and MHL~\citep{wei2026past}.
A description of baselines is given in Appendix~\ref{app:exp}.

\paragraph{Evaluation settings.}
Following \citet{rajput2023recommender}, we rank the full item set and report Recall@$K$ (R@$K$) and NDCG@$K$ (N@$K$) with $K \in \{5, 10\}$.
The checkpoint with the best validation N@10 is evaluated on the test set, and \sellname{} results are averaged over five random seeds.

\paragraph{Implementation details.}
Detailed architecture, training, and hyperparameter settings are provided in Appendix~\ref{app:hparams}.
\begin{table}[t]
    \centering
    \caption{With one history view and no re-ranking, a T5 recommender using \tokname{} achieves the highest test N@10 among the listed methods on all three datasets. ``Impr.'' is the relative gain over the strongest listed baseline on each dataset. The best and second-best results are \textbf{boldfaced} and \underline{underlined}, respectively.}
    \label{tab:tokonly}
    \small
    \begin{tabular*}{\columnwidth}{@{\extracolsep{\fill}}lrrr}
        \toprule
        Method & \textbf{Beauty} & \textbf{Sports} & \textbf{CDs} \\
        \midrule
        TIGER & .0384 & .0225 & .0411 \\
        HSTU & .0389 & .0215 & .0346 \\
        SPM-SID & .0399 & .0234 & \underline{.0424} \\
        P5-CID & \underline{.0400} & .0224 & .0416 \\
        ActionPiece (plain inference) & .0387 & \underline{.0244} & .0422 \\
        \midrule
        \oursrow \tokname{} & \textbf{.0450} & \textbf{.0251} & \textbf{.0434} \\
        \oursrow \quad\textcolor{gray}{\footnotesize $\pm$ std} & \textcolor{gray}{\footnotesize .0010} & \textcolor{gray}{\footnotesize .0004} & \textcolor{gray}{\footnotesize .0005} \\
        \oursrow Impr. & +12.5\% & +2.9\% & +2.4\% \\
        \bottomrule
    \end{tabular*}
    \vspace{-10pt}
\end{table}

\subsection{Overall Performance}
\label{sec:exp_main}
We compare \sellname{} with ID-based and generative recommendation baselines on three benchmark datasets in Table~\ref{tab:main}.
We observe that GR models outperform ID-based models on all three datasets, indicating that sharing SID tokens across items lets the model transfer what it learns about one item to related ones.
Among the generative baselines, MHL leads on Beauty and Sports, and ActionPiece on CDs.
Both learn from the sequence of interactions, MHL through a training objective that reconstructs masked history items and ActionPiece through context-dependent tokens.

\sellname{} consistently outperforms all baselines, improving N@10 over the strongest baseline by 5.0\% to 15.1\%.
\sellname{} uses interaction sequences at two stages. Its tokenizer \tokname{} pools consecutive transitions in either direction to build shared SID prefixes. Its re-ranker uses directed counts to order the retrieved candidates.
We examine both stages in Sections~\ref{sec:exp_ablation} and~\ref{sec:exp_additional}.

\subsection{Ablation Study}
\label{sec:exp_ablation}
\begin{table}[t]
\centering
\caption{Consecutive pairs give the most informative first token, and truncation raises N@10, on all three datasets. \emph{Bits} is the predictive information of $(c_1,c_2)$ on the validation set. \emph{w/o RR} / \emph{+RR}: test N@10 without / with directed re-ranking. The best and second-best results are \textbf{boldfaced} and \underline{underlined}, respectively.}
\label{tab:ablation}
\small
\begin{tabular*}{\columnwidth}{@{\extracolsep{\fill}}llrrr}
\toprule
Dataset & Variant & Bits & w/o RR & +RR \\
\midrule
\multicolumn{5}{@{}l}{\textit{First-token construction}} \\
\midrule
 & RQ-VAE & .483 & .0400 & .0477 \\
 & Content $k$-means & \underline{.676} & \underline{.0425} & \underline{.0515} \\
 & Random first token & .322 & .0406 & .0479 \\
 & Directed clusters & .669 & .0421 & .0497 \\
\oursrow \multirow{-5}{*}{\textbf{Beauty}} & \tokname{} & \textbf{.820} & \textbf{.0449} & \textbf{.0520} \\
\midrule
 & RQ-VAE & .427 & .0222 & .0286 \\
 & Content $k$-means & \underline{.438} & \underline{.0243} & \underline{.0308} \\
 & Random first token & .149 & .0194 & .0251 \\
 & Directed clusters & .350 & .0238 & .0291 \\
\oursrow \multirow{-5}{*}{\textbf{Sports}} & \tokname{} & \textbf{.560} & \textbf{.0250} & \textbf{.0310} \\
\midrule
 & RQ-VAE & .594 & .0378 & .0457 \\
 & Content $k$-means & .759 & .0383 & .0478 \\
 & Random first token & .279 & .0378 & .0461 \\
 & Directed clusters & \underline{.886} & \textbf{.0405} & \underline{.0482} \\
\oursrow \multirow{-5}{*}{\textbf{CDs}} & \tokname{} & \textbf{1.396} & \underline{.0403} & \textbf{.0494} \\
\midrule
\multicolumn{5}{@{}l}{\textit{History truncation}} \\
\midrule
 & \sellname{} w/o truncation & -- & .0405 & .0490 \\
\oursrow \multirow{-2}{*}{\textbf{Beauty}} & \sellname{} w/ truncation & -- & \textbf{.0449} & \textbf{.0518} \\
\midrule
 & \sellname{} w/o truncation & -- & .0240 & .0303 \\
\oursrow \multirow{-2}{*}{\textbf{Sports}} & \sellname{} w/ truncation & -- & \textbf{.0254} & \textbf{.0311} \\
\midrule
 & \sellname{} w/o truncation & -- & .0430 & .0519 \\
\oursrow \multirow{-2}{*}{\textbf{CDs}} & \sellname{} w/ truncation & -- & \textbf{.0446} & \textbf{.0523} \\
\bottomrule
\end{tabular*}
\vspace{-10pt}
\end{table}
We examine three parts of \sellname{}: the tokenizer \tokname{} (Section~\ref{sec:method_sid}), directed re-ranking (Section~\ref{sec:method_rerank}), and history truncation (Section~\ref{sec:method_backbone}).
In the first-token block of Table~\ref{tab:ablation} and Section~\ref{sec:exp_additional}, content $k$-means, random first tokens, and directed clusters change only the first token, while the middle-token features, generator, history truncation, and decoding stay fixed. The second block varies history truncation.
RQ-VAE denotes TIGER's tokenizer~\cite{rajput2023recommender}, an RQ-VAE on item content embeddings.

\paragraph{Tokenizer without inference-time additions.}
To test whether the gain persists without multi-view decoding or directed re-ranking, we evaluate a T5 recommender using \tokname{} with one history view and no re-ranking (Table~\ref{tab:tokonly}).
Its test N@10 exceeds the strongest listed baseline on each dataset by 2.4\% to 12.5\%.

\paragraph{First-token construction.}
The first token decides which branch of the prefix tree beam search keeps at the first step (Section~\ref{sec:method_prelim}), so we ask what it should be built from.
We compare four alternatives (Table~\ref{tab:ablation}): a random first token; RQ-VAE, which builds every SID level from item text; content $k$-means, which clusters text embeddings for the first token only; and directed clusters, which group items by the items they follow and precede.
\emph{Bits} is the predictive information that the prefix $(c_1, c_2)$ of the last history item carries about the next item, estimated from training counts on validation items without training a model. Higher means the prefix narrows down the next item more.
Across all three datasets, the two-token prefix from \tokname{} carries 21-58\% more predictive information than the next-best variant on the validation set. Before re-ranking, \tokname{} outperforms both text-based variants on N@10. After re-ranking, it achieves the highest N@10 among all tested first-token variants.
\paragraph{Directed re-ranking.}
We apply the same directed re-ranking to every tokenizer (\emph{+RR} in Table~\ref{tab:ablation}).
Re-ranking improves N@10 for every variant, and the recommender using \tokname{} scores highest on all three datasets, 8.1-9.0\% above TIGER's tokenizer with the same re-ranking.
We show that the improvement from re-ranking depends on direction, since counts pooled over both orders yield a smaller gain and reversed counts reduce N@10 below that without re-ranking. Appendix~\ref{app:direction} reports the full comparison.
Re-ranking only reorders the candidates that survive beam search, so it cannot recover a target whose prefix was pruned.
Figure~\ref{fig:survival} shows that 2.8-6.2 times as many tail targets survive the final decoding step with \tokname{} as with RQ-VAE.
These results show that re-ranking does not replace a well-built first token.

\paragraph{History truncation.}
When \sellname{} truncates an older history item, it keeps the first token on the assumption that this token still helps predict the next item as explained in Section~\ref{sec:method_backbone}.
To test this design, we compare the truncation setting with the full-SID setting (Table~\ref{tab:ablation}).
Switching to the full-SID setting lowers N@10 on all three datasets by 3.6-9.8\% without re-ranking and by 0.8-5.4\% with it.
For rare item-target pairs, individual counts are small, while the first token pools counts across items that share it.
Figure~\ref{fig:lag_info} shows that at every tested lag, these pooled counts predict the next item better on the validation set than counts for individual item SIDs.

\subsection{Further Analysis}
\label{sec:exp_additional}
\begin{table}[t]
    \centering
    \caption{ \tokname{} gives the best tail and mid-frequency R@10 on all three datasets. Test R@10 before re-ranking. Tail, mid, and head targets occur 0-4, 5-19, and 20 or more times in training. The best and second-best results are \textbf{boldfaced} and \underline{underlined}.}
    \label{tab:analysis}
    \small
    \begin{tabular*}{\columnwidth}{@{\extracolsep{\fill}}llrrr}
        \toprule
        Dataset & Tokenizer & Tail & Mid & Head \\
        \midrule
         & RQ-VAE & .0030 & .0297 & \underline{.1571} \\
         & Content $k$-means & \underline{.0167} & \underline{.0426} & .1521 \\
         & Directed clusters & .0070 & .0369 & \textbf{.1573} \\
        \oursrow \multirow{-4}{*}{\textbf{Beauty}} & \tokname{} & \textbf{.0216} & \textbf{.0450} & .1558 \\
        \midrule
         & RQ-VAE & .0003 & .0078 & .1055 \\
         & Content $k$-means & \underline{.0010} & \underline{.0122} & .1116 \\
         & Directed clusters & .0003 & .0095 & \underline{.1121} \\
        \oursrow \multirow{-4}{*}{\textbf{Sports}} & \tokname{} & \textbf{.0052} & \textbf{.0159} & \textbf{.1124} \\
        \midrule
         & RQ-VAE & .0003 & .0122 & .1276 \\
         & Content $k$-means & .0009 & .0164 & \underline{.1305} \\
         & Directed clusters & \underline{.0010} & \underline{.0173} & \textbf{.1334} \\
        \oursrow \multirow{-4}{*}{\textbf{CDs}} & \tokname{} & \textbf{.0045} & \textbf{.0230} & .1256 \\
        \bottomrule
    \end{tabular*}
    \vspace{-10pt}
\end{table}

\subsubsection{Performance w.r.t.\ Target Popularity}
\label{sec:exp_popularity}
Under \tokname{}, a rare item shares its first token with the items it appears next to in user histories (Section~\ref{sec:method_graph}), so the model learns that token from all of them rather than from the rare item alone.
Table~\ref{tab:analysis} splits test targets by their number of training occurrences into tail (0-4), mid (5-19), and head (20+).
RQ-VAE almost never retrieves tail targets, whereas the tail R@10 of \tokname{} is 7 to 17 times as high; mid targets gain as well, and head targets change little.
With \tokname{}, tail R@10 is 1.3 to 5.2 times as high as with content $k$-means, and mid R@10 is higher on all three datasets as shown in Table~\ref{tab:analysis}.
Grouping items by directed transitions does not recover this gain. With directed clusters, tail R@10 falls below \tokname{} on all three datasets and below content $k$-means on Beauty and Sports.
These results show that a first token built from user sequences helps on targets with little training data rather than on popular ones.

\subsubsection{Beam Survival w.r.t.\ Decoding Step}
\label{sec:exp_survival}
\begin{figure}[t]
    \centering
    \includegraphics[width=\columnwidth,keepaspectratio]{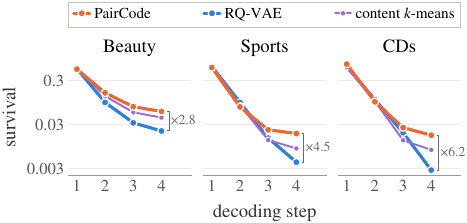}
    \caption{At the final decoding step, 2.8-6.2 times as many tail targets survive with \tokname{} as with RQ-VAE, although survival is similar after step 1. Share of tail targets with an SID prefix in the beam after each decoding step (log scale). Brackets give the ratio of \tokname{} to RQ-VAE at the final step.}
    \label{fig:survival}
\end{figure}

A target can be recommended only if its complete SID survives beam search, and once one of its prefixes is pruned it cannot come back~\citep{zhuo2020learning}.
Following \citet{wang2026understanding} and \citet{zou2026residreachability}, Figure~\ref{fig:survival} tracks the share of tail targets whose SID prefix is still in the beam after each decoding step (\emph{beam survival}).
Beam survival shows where in decoding the tail gain of Section~\ref{sec:exp_popularity} arises.
We include content $k$-means, the closest first-token alternative in Table~\ref{tab:ablation}, decoded the same way.
All three curves are close after the first token, but that of \tokname{} falls least over the last tokens and ends highest on every dataset: 1.4 to 2.2 times as high as content $k$-means and 2.8 to 6.2 times as high as RQ-VAE.
With the same decoding procedure, more tail targets survive to the final step with \tokname{} than with either content-based tokenizer.

\subsubsection{Information w.r.t.\ History Position}
\label{sec:exp_lag}
\begin{figure}[t]
    \centering
    \includegraphics[width=\columnwidth,keepaspectratio]{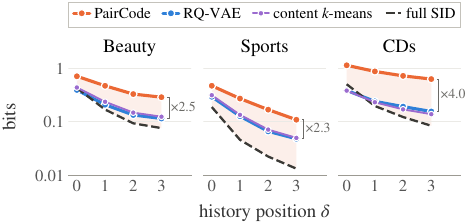}
    \caption{At every history position, counts pooled by the first token of \tokname{} predict the next item better than counts for individual items.
    We plot the gain over a popularity-only predictor on validation sequences (bits, log scale), with $\delta=0$ for the most recent item.
    The dashed line shows the full-SID score, and the shaded band marks the gap to \tokname{}.}
    \label{fig:lag_info}
\end{figure}

History truncation retains the first token of each truncated item (Section~\ref{sec:method_backbone}), on the assumption that this token still helps predict the next item.
Figure~\ref{fig:lag_info} measures predictive information on the validation set for a history item $\delta$ steps before the most recent one.
Predictive information falls with $\delta$ for all three tokenizers, but at lags 1-3 the first token of \tokname{} carries about 2 to 4 times the information of the stronger content-based first token.
At every lag, the estimate from first-token counts also exceeds that from full-SID counts, consistent with the first token pooling counts across items that share it.
These results help explain the gain from truncation in Section~\ref{sec:exp_ablation}, since the retained token remains predictive even three steps back in the history.

\subsection{Case Study}
\label{sec:exp_case}
\begin{figure}[t]
    \centering
    \includegraphics[width=\columnwidth,keepaspectratio]{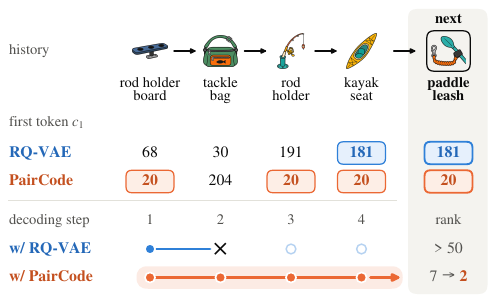}
    \caption{\tokname{} puts the paddle leash in the same branch as the fishing setup bought before it, so beam search keeps it where RQ-VAE prunes it. One Sports test user. With RQ-VAE, beam search prunes the leash at step 2. With \tokname{}, it survives all four steps, and \sellname{} moves it from 7th to 2nd by re-ranking. Filled cells mark matches to the leash's first token, dots mark surviving prefixes, the cross marks pruning, and open rings mark steps the leash never reaches. Both use the same decoding, ranks are before $\rightarrow$ after re-ranking, and $>50$ means outside the 50 candidates.}
    \label{fig:case_user}
    \vspace{-15pt}
\end{figure}

We trace two Sports test users through both tokenizers, the first in detail shown in Figure~\ref{fig:case_user}.
The user fishes from a kayak and next buys a paddle leash, an item seen 11 times in training.
With either tokenizer, the leash remains in the beam after step 1 in all five history views.
With RQ-VAE, beam search prunes it at step 2 in every view.
With \tokname{}, it survives all four steps. \sellname{} ranks it 7th after decoding and 2nd after re-ranking.
The first tokens show where the two tokenizers part ways.
Before the leash, the user bought a rod holder board, a tackle bag, a rod holder, and a seat back for a sit-on-top kayak.
RQ-VAE files the two rod holders under different first tokens and gives the leash the first token of the kayak seat alone.
\tokname{} assigns the same first token to the leash, the rod holder board, the rod holder, and the kayak seat. The leash and seat also share their second token.
For this user, the first token carries the fishing setup through decoding, and re-ranking only refines the order.

The second user ends the history with the camp stove of Figure~\ref{fig:motivation} and next buys the pot, which follows the same course as the leash.
With RQ-VAE, the first token of the pot survives step 1 in all five views, but beam search prunes the pot at step 2 in every view, and two other stoves enter the top five.
With \tokname{}, the stove and the pot share their first two tokens, and \sellname{} ranks the pot first after decoding.
In both users, the target survives the first step with either tokenizer and is lost at the second only with RQ-VAE.

%% file: sections/conclusion.tex
\section{Conclusion}
\label{sec:conclusion}

We studied how the order of user interactions should enter the semantic IDs of generative recommendation.
The order carries a symmetric part, which items are used together, and a directional part, which item comes next.
\sellname{} factorizes each sequence accordingly, with a tokenizer, \tokname{}, that builds the first token from consecutive item pairs in either order, and a simple re-ranking step that uses their direction.
The resulting SIDs stay static and need no pretrained recommender to embed the items, yet \sellname{} outperforms ID-based and generative baselines on three datasets, with the largest relative gains on rare items. 
The first token also summarizes an item well enough that older history items can be represented by their first token alone. 
The question of which items share a prefix has mostly been left to content encoders, and our results suggest it should be designed directly. 
Learned alternatives to \tokname{} could build the same kind of first token, and the same factorization may apply to other settings that decode hierarchical codes with beam search, such as generative document retrieval.

\section*{Impact Statement}
This paper presents a tokenizer and a re-ranking step for generative recommendation, with the aim of making personalized recommendation more accurate. We do not see societal consequences beyond those of recommender systems in general.

%% file: sections/appendix.tex
\section{Notation}
\label{app:notation}

Table~\ref{tab:notation} summarizes the notation used across the paper.

\begin{table*}[htbp]
\centering
\caption{Summary of notation used in \sellname{}.}
\label{tab:notation}
\small
\begin{tabular}{lll}
\toprule
\textbf{Stage} & \textbf{Symbol} & \textbf{Description} \\
\midrule
\multirow{2}{*}{Task}
& $\mathcal{I},\; i,\; y$ & Item catalog, item index, and target next item ($y = i_{T+1}$) \\
& $h = (i_1, \ldots, i_T),\; T$ & Chronological interaction history and sequence length \\
\midrule
\multirow{3}{*}{Model}
& $c(i) = (c_1(i), \ldots, c_L(i))$ & Static $L$-token semantic ID (SID) of item $i$ ($L = 4$) \\
& $c_{\le \ell}(i),\; c_{<\ell}(y)$ & Length-$\ell$ SID prefix of $i$ and generated prefix of $y$ \\
& $K_\ell,\; p_\theta$ & Codebook size at level $\ell \in \{1, \ldots, L\}$ and autoregressive generator \\
\midrule
\multirow{8}{*}{Tokenizer}
& $n_{ij},\; w_{ij}$ & Directed count ($i \to j$, $i \neq j$) and symmetric count $w_{ij} = n_{ij} + n_{ji}$ \\
& $\mathcal{N}_{\mathrm{text}},\; k$ & Sparse $k$-NN text graph over $\{t_i\}$ and neighborhood size \\
& $s_{ij} = \max(\cos(t_i, t_j), 0)$ & Non-negative cosine weight for $(i, j) \in \mathcal{N}_{\mathrm{text}}$ \\
& $\lambda,\; \lambda_c,\; \lambda_q$ & Content weight (Eq.~\eqref{eq:slow}), and weights for $c_1$ ($\lambda_c$) and $c_{2:L-1}$ ($\lambda_q$) \\
& $z_i \in \mathbb{R}^d,\; Z^{(c)},\; Z^{(q)}$ & Relational embedding of $i$, and embedding sets for $\lambda_c$ and $\lambda_q$ \\
& $\operatorname{deg}(i),\; |E|$ & Weighted degree $\sum_j [w_{ij} + \lambda(s_{ij} + s_{ji})]$ and total edge count \\
& $\beta_1,\; \beta_2$ & Covariance and mean anti-collapse weights (Eq.~\eqref{eq:slow}) \\
& $\bar{t}_i \in \mathbb{R}^{d_t},\; x_i$ & Unit-normalized PCA text vector and combined vector $\frac{1}{\sqrt{2}}[z_i^{(q)}; \bar{t}_i]$ \\
\midrule
\multirow{2}{*}{Training}
& $\delta,\; \rho$ & Lag before $i_T$ ($\delta = 0$ for $i_T$) and full-SID retention base $\rho^\delta$ \\
& $I(i; y),\; I(c_1(i); y)$ & Mutual information between $i$ (or first token $c_1(i)$) and $y$ \\
\midrule
\multirow{4}{*}{Inference}
& $N,\; \mathcal{B}(h),\; V,\; r_j$ & Beam width, candidate set, truncated views, and aggregated rank of $j$ \\
& $n_{i\cdot},\; n_{\cdot j},\; \tau,\; \sigma$ & Out-total, in-total, mean out-transitions, and scale constant \\
& $A_{ij}$ & Normalized directed transition score $i \to j$ (Eq.~\eqref{eq:transition}) \\
& $\alpha,\; \gamma,\; m$ & Re-ranking weight, lag discount, and window size (Eq.~\eqref{eq:rerank}) \\
\midrule
\multirow{2}{*}{Analysis}
& $\mathcal{U}_{\mathrm{tail}},\; \mathcal{B}_d(u, v),\; S_d$ & Tail users (0-4 train count), step-$d$ beam in view $v$, and survival rate \\
& $n(g, y),\; b$ & Training count from history representation $g$ to $y$ and smoothing weight \\
\bottomrule
\end{tabular}
\end{table*}

\section{Implementation and Hyperparameters}
\label{app:hparams}

Table~\ref{tab:hparams} summarizes the implementation and hyperparameter settings for \sellname{} across Beauty, Sports, and CDs. Where settings vary across datasets, values are listed in the order Beauty, Sports, and CDs.

\begin{table}[htbp]
\centering
\caption{Implementation and hyperparameter settings for \sellname{}. Dataset-specific values are ordered Beauty / Sports / CDs.}
\label{tab:hparams}
\small
\begin{tabular}{lll}
\toprule
Component & Setting & Value \\
\midrule
\multirow{6}{*}{Relational embedding}
& Dimension $d$ & 64 \\
& Text neighbors $k$ & 10 \\
& Anti-collapse weights $\beta_1 = \beta_2$ & 10 \\
& Optimizer & Adam \\
& Learning rate & 0.01 \\
& Stopping & Validation-transition criterion \\
\midrule
\multirow{5}{*}{Semantic ID}
& First-token clusters $K_1$ & 256 / 256 / 64 \\
& Coarse content weight $\lambda_c$ & 1 / 0.1 / 0.1 \\
& Quantizer content weight $\lambda_q$ & 0.1 / 0.1 / 0.1 \\
& Levels 2-3 & RQ-VAE, 256 codes each \\
& Fourth token & $\operatorname{index}(i) \bmod 256$ \\
\midrule
\multirow{6}{*}{Generator}
& Backbone & T5 encoder--decoder \\
& Encoder / decoder layers & 4 / 4 \\
& Attention heads & 6 \\
& Model dimension & 128 / 128 / 256 \\
& FFN dimension & 1024 / 1024 / 2048 \\
& Max history length & 20 \\
\midrule
\multirow{3}{*}{Optimization}
& Generator learning rate & 0.003 / 0.003 / 0.001 \\
& Weight decay & 0.15 / 0.15 / 0.07 \\
& LR schedule / warmup & Cosine / 10,000 steps \\
\midrule
\multirow{6}{*}{Inference}
& History retention $\rho$ & 0.8 \\
& History views $V$ & 5 \\
& Beam width $N$ & 50 \\
& Candidate aggregation & Reciprocal-log rank \\
& Re-ranking window $m$ & 4 \\
& Re-ranking $\gamma$, $\alpha$ & 0.3, 2 \\
\bottomrule
\end{tabular}
\end{table}

\paragraph{Text features and relational embeddings.}
Item text metadata is encoded with \texttt{sentence-t5-base}~\citep{ni2022sentence} and reduced by whitened PCA to 128 dimensions, which define the text neighbors. a further PCA to $d_t = 64$ dimensions, unit-normalized, gives $\bar{t}_i$.
Relational embeddings ($d=64$) are trained on consecutive training-sequence transitions in either order with $k=10$ text neighbors and full-batch Adam (learning rate $0.01$, up to $100{,}000$ steps, early stopping on validation transitions).
In implementation, the two anti-collapse terms in Eq.~\eqref{eq:slow} weight items by normalized degree $\operatorname{deg}(i) / \sum_j \operatorname{deg}(j)$ (covariance around the degree-weighted mean) and divide the smoothness terms by $\sum_j \operatorname{deg}(j)$. This matches Eq.~\eqref{eq:slow} up to rescaling of $Z$ (removed by $\ell_2$ normalization) and $\beta_2$. $\beta_1 = \beta_2 = 10$ refers to this normalized form.
Separate runs produce $Z^{(c)}$ (with $\lambda_c$) for first-token clustering and $Z^{(q)}$ (with $\lambda_q = 0.1$) for quantization.

\paragraph{Direction does not reach the tokenizer.}
Each directed count splits into an order-free part and a direction part, $n_{ij} = n^{+}_{ij} + n^{-}_{ij}$ with $n^{+}_{ij} = \frac{1}{2}(n_{ij} + n_{ji})$ and $n^{-}_{ij} = \frac{1}{2}(n_{ij} - n_{ji})$, so that $n^{-}_{ij} = -n^{-}_{ji}$.
The pair term of Eq.~\eqref{eq:slow} weighs each pair by the symmetric distance $d_{ij} = \|z_i - z_j\|_2^2$, so the direction part cancels,
\begin{equation*}
    \sum_{i<j} w_{ij}\, d_{ij}
    = \sum_{i \neq j} n_{ij}\, d_{ij}
    = \sum_{i \neq j} n^{+}_{ij}\, d_{ij} + \sum_{i<j} \bigl(n^{-}_{ij} + n^{-}_{ji}\bigr)\, d_{ij}
    = \sum_{i \neq j} n^{+}_{ij}\, d_{ij}.
\end{equation*}
Equation~\eqref{eq:slow} would therefore be the same if it were written with the directed counts $n_{ij}$, so pooling the two directions loses nothing for this objective.
Flipping a pair replaces $n_{ij}$ by $n_{ji}$, which leaves $w_{ij}$, the degrees, and Eq.~\eqref{eq:slow} unchanged. Since the first token is $k$-means on $Z^{(c)}$ and the remaining tokens are computed from $Z^{(q)}$ and the text, the SIDs are unchanged as well.
The direction $n^{-}_{ij}$ enters \sellname{} only through the re-ranking score $A_{ij}$ in Eq.~\eqref{eq:transition}.

\paragraph{Prefix-preserving quantization.}
First tokens $c_1$ are assigned by $k$-means on $Z^{(c)}$ with $K_1$ clusters per dataset.
Holding $c_1$ fixed, the RQ-VAE quantizes middle levels from:
\begin{equation}
x_i = \frac{1}{\sqrt{2}} \bigl[ z_i^{(q)};\, \bar{t}_i \bigr],
\end{equation}
using two codebooks of size $256$, trained for $500$ epochs with AdamW (batch size $2048$, learning rate $10^{-3}$ with $50$-epoch linear warmup then constant, zero weight decay, gradient clip norm $1.0$, commitment weight $\beta = 0.25$), selecting checkpoints by training loss.
The fourth token is set via:
\begin{equation}
c_4(i) = \operatorname{index}(i) \bmod 256,
\end{equation}
reducing collisions among items sharing $(c_1, c_2, c_3)$.

\paragraph{Generator training and inference.}
The T5 encoder--decoder generator (architecture dimensions and weight decay following~\citet{hou2025actionpiece}) is trained with AdamW (batch size $256$, up to $200$ epochs, dropout $0.1$, gradient clip norm $1.0$), evaluating validation N@10 every three epochs on a single truncated history view ($\rho = 0.8$), with early-stopping patience of $60$ epochs on Beauty and Sports and $20$ epochs on CDs, retaining the best validation N@10 checkpoint.
At inference, $V=5$ stochastically truncated history views are decoded with beam search of width $N=50$ and merged via reciprocal-log rank aggregation, followed by directed re-ranking over the last $m=4$ history items ($\gamma=0.3$, $\alpha=2$) using training transition counts.

\paragraph{Selection and seeds.}
Generator learning rate, $K_1$, history truncation, and $\lambda_c$ were chosen on validation N@10 (single view), and re-ranking parameters on validation candidate lists.
Five-seed runs use generator seeds $2024$--$2028$ over one built tokenizer per dataset, implemented in PyTorch on GPU hardware.

\section{Experimental Details}
\label{app:exp}

\subsection{Datasets and Splits}
\label{app:exp_datasets}

We evaluate on the 5-core Beauty, Sports and Outdoors (Sports), and CDs and Vinyl (CDs) subsets of Amazon Reviews 2014~\citep{mcauley2015image}.
These benchmarks are used by prior generative recommendation work~\citep{rajput2023recommender,hou2025actionpiece}, so our results are directly comparable with published numbers. CDs, with 3.7 times as many interactions as Sports, tests whether the gains hold at a larger scale.
Interactions per user are ordered chronologically. the final interaction is held out for testing, the preceding one for validation, and earlier interactions form the training sequence.
Tokenizer construction uses training interactions, and validation transitions guide early stopping of relational embedding optimization.

\subsection{Baselines and Evaluation Protocol}
\label{app:exp_baselines}

\paragraph{Compared methods.}
We compare \sellname{} against:
\begin{itemize}
    \item \textbf{BERT4Rec}~\citep{sun2019bert4rec}: ID-based sequential recommender trained with a masked-item objective on a bidirectional Transformer.
    \item \textbf{SASRec}~\citep{kang2018self}: ID-based sequential recommender using causal self-attention for next-item prediction.
    \item \textbf{TIGER}~\citep{rajput2023recommender}: generative recommender using RQ-VAE semantic IDs from item text with an encoder--decoder Transformer.
    \item \textbf{P5-CID}~\citep{hua2023p5cid}: generative recommender using hierarchical spectral cluster IDs from user--item interactions.
    \item \textbf{HSTU}~\citep{zhai2024actions}: generative recommender over discretized item features with hierarchical sequential transduction units.
    \item \textbf{SPM-SID}~\citep{singh2024better}: merges frequent semantic ID patterns into new tokens via SentencePiece for sequence modeling.
    \item \textbf{ActionPiece}~\citep{hou2025actionpiece}: context-aware tokenizer merging co-occurring features within and across adjacent interactions.
    \item \textbf{RPG}~\citep{hou2025generating}: parallel generation of multi-token semantic IDs.
    \item \textbf{MHL}~\citep{wei2026past}: generative recommender trained with an auxiliary masked-history recovery objective.
\end{itemize}

\paragraph{Evaluation protocol.}
Main results in Table~\ref{tab:main} follow reported figures from prior work: ActionPiece~\citep{hou2025actionpiece} for the shared baseline table (which draws Beauty and Sports numbers for BERT4Rec, SASRec, and TIGER from their original papers~\citep{sun2019bert4rec,kang2018self,rajput2023recommender}), and RPG~\citep{hou2025generating} and MHL~\citep{wei2026past} from their respective papers, with ``--'' for unreported entries.
By contrast, controlled tokenizer and re-ranking comparisons run inside a single shared pipeline.
Metrics (R@5, R@10, N@5, N@10) are computed over the full item catalog on each user's held-out test item, selecting the checkpoint with best validation N@10.
Main \sellname{} results report the mean and sample standard deviation over the five seeds. controlled analyses use $K_1=256$ and $\lambda_c=\lambda_q=0.1$ unless otherwise stated.
For Table~\ref{tab:tokonly} without inference-time additions, \sellname{} uses one history view and no re-ranking (mean N@10: .0450 Beauty, .0251 Sports, .0434 CDs. five views give .0453, .0253, .0443), and ActionPiece uses set permutation regularization in training with plain segmentation at inference~\citep[Table~5, row 3.2]{hou2025actionpiece}.

\subsection{Ablation and Hierarchy Details}
\label{app:exp_ablations}

\paragraph{Directed clusters.} The directed-clusters variant (Table~\ref{tab:ablation}) assigns the first token by $k$-means on item embeddings that keep each item's outgoing and incoming transitions separate, built from training transitions only.

\paragraph{History truncation.}
\label{app:truncation}
In the history-truncation ablation (Table~\ref{tab:ablation}), the same tokenizer and generator are trained with and without truncating older history items to their first token ($K_1=256$ on Beauty and Sports, $K_1=64$ on CDs). Without truncation, only a single history view is used because multi-view sampling is driven by truncation. The first-token rows of Table~\ref{tab:ablation} use separate runs with $K_1=256$, so the \tokname{} values differ between the two blocks.

\paragraph{Direction in re-ranking.}
\label{app:direction}
Table~\ref{tab:direction} re-ranks the saved top-50 candidate lists of the five main runs per dataset with Eq.~\eqref{eq:rerank}, changing only the counts behind $A_{ij}$ in Eq.~\eqref{eq:transition}, which are the directed counts $n_{ij}$ of \sellname{}, the pooled counts $n_{ij} + n_{ji}$, or the reversed counts $n_{ji}$. Each variant is normalized in the same way, with its own totals, $\tau$, and $\sigma$, and uses the same $\alpha$, $\gamma$, and $m$.

\begin{table*}[htbp]
\centering
\caption{Directed counts give the best re-ranking on all three datasets, and reversed counts fall below no re-ranking. Test R@10 and N@10, mean over the five main runs per dataset. The best results are \textbf{boldfaced}.}
\label{tab:direction}
\small
\begin{tabular}{lrrrrrr}
\toprule
 & \multicolumn{2}{c}{\textbf{Beauty}} & \multicolumn{2}{c}{\textbf{Sports}} & \multicolumn{2}{c}{\textbf{CDs}} \\
\cmidrule(lr){2-3}\cmidrule(lr){4-5}\cmidrule(lr){6-7}
Counts in $A_{ij}$ & R@10 & N@10 & R@10 & N@10 & R@10 & N@10 \\
\midrule
No re-ranking & .0806 & .0453 & .0479 & .0253 & .0784 & .0443 \\
Directed $n_{ij}$ (\sellname{}) & \textbf{.0861} & \textbf{.0525} & \textbf{.0539} & \textbf{.0313} & \textbf{.0868} & \textbf{.0519} \\
Pooled $n_{ij} + n_{ji}$ & .0839 & .0490 & .0522 & .0293 & .0857 & .0490 \\
Reversed $n_{ji}$ & .0755 & .0366 & .0456 & .0223 & .0765 & .0385 \\
\bottomrule
\end{tabular}
\end{table*}

\subsection{Beam Survival and Lag Information}
\label{app:exp_diagnostics}

\paragraph{Beam survival.}
\label{app:survival}
Because beam search retains only the top-$N$ partial SIDs after each decoding step, pruning an ancestor prefix permanently removes any target beneath it from that branch~\citep{zhu2018learning,zhuo2020learning}.
For tail test users $\mathcal{U}_{\text{tail}}$ (0-4 training occurrences) and beam candidate sets $\mathcal{B}_d(u,v)$ of size $N=50$ at step $d$ across views $v \in \{1,\dots,V\}$, beam survival is:
\begin{equation}
S_d = \frac{1}{V\,|\mathcal{U}_{\text{tail}}|} \sum_{u \in \mathcal{U}_{\text{tail}}} \sum_{v=1}^{V}\mathbb{1}\!\left[\bigl(c_1(y_u), \dots, c_d(y_u)\bigr) \in \mathcal{B}_d(u,v)\right].
\end{equation}
Here $S_4$ equals single-search Recall@50 prior to multi-view merging and re-ranking. Figure~\ref{fig:survival} plots $S_1,\dots,S_4$ from beams ($K_1=256$) across datasets tail targets.

\paragraph{Information by history lag.}
\label{app:lag_info}
For item $x$ located $\delta$ steps before the last history item and next item $y$, we estimate predictive information on validation steps using training counts $n(g,y)$ and $n(g)=\sum_y n(g,y)$ with add-one marginal $P(y)$:
\begin{equation}
P(y \mid g) = \frac{n(g,y) + b\,P(y)}{n(g) + b},
\end{equation}
reporting the mean of $\log_2 P(y \mid g) - \log_2 P(y)$ in bits (smoothing $b$ selected on a grid from $0.1$ to $10^4$ per row. a variational lower bound~\citep{barber2004algorithm,poole2019variational} with Dirichlet smoothing~\citep{mackay1995hierarchical}, approximate due to estimated $P(y)$).
Table~\ref{tab:ablation} uses $g=(c_1(x), c_2(x))$ at $\delta=0$. Table~\ref{tab:lag_info} evaluates $g=c_1(x)$ across $\delta \in \{0,1,2,3\}$ and compares against $g=x$ (\emph{Full SID}).

\begin{table}[htbp]
\centering
\caption{Validation predictive information (bits) about the next item $y$ from $g = c_1(x)$ at lag $\delta$ before the last history item vs.\ \emph{Full SID} ($g = x$). Bold marks the best first token per dataset and lag.}
\label{tab:lag_info}
\small
\begin{tabular}{llrrrr}
\toprule
Dataset & Representation & $\delta = 0$ & $\delta = 1$ & $\delta = 2$ & $\delta = 3$ \\
\midrule
\multirow{3}{*}{Beauty} & RQ-VAE & .394 & .209 & .134 & .115 \\
 & Content $k$-means & .437 & .237 & .149 & .125 \\
 & \tokname{} & \textbf{.708} & \textbf{.470} & \textbf{.330} & \textbf{.288} \\
\cmidrule(lr){2-6}
 & Full SID & .428 & .170 & .094 & .076 \\
\midrule
\multirow{3}{*}{Sports} & RQ-VAE & .294 & .128 & .066 & .048 \\
 & Content $k$-means & .314 & .135 & .072 & .050 \\
 & \tokname{} & \textbf{.471} & \textbf{.272} & \textbf{.169} & \textbf{.110} \\
\cmidrule(lr){2-6}
 & Full SID & .189 & .046 & .023 & .013 \\
\midrule
\multirow{3}{*}{CDs} & RQ-VAE & .386 & .241 & .192 & .156 \\
 & Content $k$-means & .383 & .232 & .171 & .139 \\
 & \tokname{} & \textbf{1.135} & \textbf{.872} & \textbf{.721} & \textbf{.628} \\
\cmidrule(lr){2-6}
 & Full SID & .503 & .197 & .123 & .084 \\
\bottomrule
\end{tabular}
\end{table}